\documentclass{aa}  

\usepackage{graphicx}
\usepackage{natbib}
\bibpunct{(}{)}{;}{a}{}{,} % to follow the A&A style
\usepackage[varg]{txfonts}
\usepackage[colorlinks=true,linkcolor=blue,allcolors=blue]{hyperref}
\usepackage{multirow}
\usepackage{placeins}
\def\h2{H$_{\rm 2}$}

\def\mout{\,M$\rm _{\odot}\, yr^{-1}$}

\def\cm3{$\rm cm^{-3}$}

\def\s3{[S\textsc{iii}]}

\newcommand{\kms}{\,\hbox{\hbox{km}\,\hbox{s}$^{-1}$}}

\newcommand{\ergs}{\,\hbox{\hbox{erg}\,\hbox{s}$^{-1}$}}

\newcommand{\acl}{$\alpha^{6 \rm GHz}_{1.4\rm GHz}$}
\usepackage[splitrule]{footmisc}
\begin{document}

   \title{High-resolution VLA imaging reveals compact jets and large-scale diffuse radio emission in optically selected "radio-quiet" quasars}

   %\subtitle{Subtitle}
   \titlerunning{Compact jets and large-scale diffuse radio emission in radio-quiet quasars}

%%%%%%%%%%%%%%%%%%%%%%%%%%%%%%%%%%%%%%%%
% Please do not include ORCIDs next to author names.
% Only ORCIDs authenticated by individual authors in EDP Sciences editorial system will be taken into account.
% ORCIDs included here will be removed.
%%%%%%%%%%%%%%%%%%%%%%%%%%%%%%%%%%%%%%%%

  \author{A. Audibert \inst{1,2} \and C. Ramos Almeida \inst{1,2} 
   \and P. Dabhade\inst{3} \and G. Bruni\inst{4}  \and R. Morganti\inst{5,6} \and T. Oosterloo\inst{5,6}  \and F. Panessa\inst{4} \and D. Mukherjee\inst{7} \and M. Meenakshi\inst{8}  \and S. Garc{\'i}a-Burillo\inst{9} \and F. Combes\inst{10}   \and T. Storchi-Bergmann\inst{11} \and B. Dall’Agnol de Oliveira\inst{12} \and G. Speranza\inst{13} \and J. C. S. Pierce\inst{14} }

\institute{Instituto de Astrof\' isica de Canarias, Calle V\' ia L\'actea, s/n, E-38205, La Laguna, Tenerife, Spain  \email{anelise.audibert@iac.es} \and
 Departamento de Astrof\' isica, Universidad de La Laguna, E-38206, La Laguna, Tenerife, Spain  \and
Astrophysics Division, National Centre for Nuclear Research, Pasteura 7, 02-093 Warsaw, Poland \and
INAF - Istituto di Astrofisica e Planetologia Spaziali, via del Fosso del Cavaliere 100, Roma, I-00133, Italy \and 
ASTRON, the Netherlands Institute for Radio Astronomy, Oude Hoogeveensedijk 4, 7991 PD, Dwingeloo, The Netherlands \and
 Kapteyn Astronomical Institute, University of Groningen, Postbus 800, 9700 AV Groningen, The Netherlands \and
 IUCAA, Post Bag 4 Ganeshkhind, Savitribai Phule Pune University Campus Pune 411007, India \and
 Leibniz Institute for Astrophysics, An der Sternwarte 16, D-14482 Potsdam, Germany \and
Observatorio Astron{\'o}mico Nacional (OAN-IGN)-Observatorio de Madrid, Alfonso XII, 3, 28014 Madrid, Spain \and 
 Observatoire de Paris, LUX, Collège de France, CNRS, PSL University, Sorbonne University, 75014, Paris, France \and
  Departamento de Astronomia, Universidade Federal do Rio Grande do Sul, IF, CP 15051, 91501-970 Porto Alegre, RS, Brazil \and
 Zentrum für Astronomie der Universität Heidelberg, Astronomisches Rechen-Institut, Mönchhofstr, 12-14, 69120 Heidelberg, Germany \and
 Instituto de F\'isica Fundamental, CSIC, Calle Serrano 123, 28006 Madrid, Spain \and
 Centre for Astrophysics Research, University of Hertfordshire, College Lane, Hatfield AL10 9AB, UK }

   \date{Received 21 September 2026 / Accepted 2 December 2026}
\authorrunning{A. Audibert et al.}

% \abstract{}{}{}{}{}
% 5 {} token are mandatory
 
  \abstract
   {The radio emission in quasars with low-to-intermediate radio luminosities, commonly classified as radio-quiet, despite its modest power, often reveals complex morphologies that suggest interactions between the active galactic nucleus (AGN) and the host galaxy. We present a study of the radio properties of three quasars from the Quasar Feedback (QSOFEED) sample, observed with the Karl G. Jansky Very Large Array (VLA) in A-configuration at L- and C-bands (1--2 and 4--8\,GHz, respectively). The L-band data ($\sim$1.5\arcsec\ resolution) reveal diffuse, low-surface-brightness structures with extents of $\sim$25--75\,kpc, while the higher-resolution C-band observations ($\sim$0\farcs35) resolve compact jet-like structures with projected extents of $\sim$4--12\,kpc. The three quasars exhibit steep integrated radio spectral indices ($-1.6\lesssim\alpha_{\rm1.4GHz}^{\rm6GHz}\lesssim-0.5$), consistent with optically thin synchrotron emission and supporting an AGN origin for the radio continuum. The spatially resolved in-band C-band spectral indices are also steep, with mean values of -1.4$<\alpha^{8GHz}_{4GHz}<$-0.8, while a flat-spectrum core ($\alpha^{8GHz}_{4GHz}\approx$0.15) is identified in the NE nucleus of the dual AGN candidate J0841. Remarkably, all three objects in this pilot sample show resolved radio morphologies, while their host galaxies span a range of evolutionary stages, from apparently undisturbed systems to ongoing and post-merger galaxies, suggesting that AGN-related radio structures are not restricted to a single stage of galaxy evolution. The coexistence of diffuse large-scale emission and compact jet-like structures indicates that radio emission provides an efficient channel for coupling the central engine to the surrounding interstellar medium. These findings support the view that radio emission in radio-quiet quasars might play an important role in feedback mechanisms, potentially impacting the evolution of their host galaxies.
}

   \maketitle
\nolinenumbers

%%%%%%%%%%%%%%%%%%%%%%%%%%%%%%%%%%%%%%%%%%%%%%%%%%%%%%%%%%%%%%
\section{Introduction}

Active galactic nuclei (AGN) are capable of injecting enormous amounts of energy and momentum into their host galaxies through radiation, winds, and radio jets, altering the thermal and dynamical state of the surrounding medium over a wide range of spatial scales \citep{McNamaraNulsen2007,fabian12,ward24,harrison24}. AGN feedback is therefore considered a fundamental ingredient of modern galaxy evolution models, as it can suppress or regulate star formation, influence the growth of the host galaxy, and contribute to the observed co-evolution of supermassive black holes (SMBHs) and their hosts \citep[e.g.][]{croton06,dimatteo08,KormendyHo2013,harrison17,nelson19,valentini20}.

AGN feedback is commonly described as operating through two principal channels: the radiative (or quasar) mode and the kinetic (or radio) mode \citep{fabian12,dubois16}. The radiative mode is expected to dominate in luminous AGN with high accretion rates, where radiation-driven winds deposit energy into the surrounding gas \citep{king03,zubovas12,bieri17}. The kinetic mode is traditionally associated with collimated relativistic jets in radio-loud AGN, which inject mechanical energy into the interstellar medium (ISM) and the surrounding circumgalactic and intracluster media, regulating gas cooling and galaxy growth \citep[e.g.][]{croton06,bourne17,bourne23, mukherjee25}. While radiative feedback is expected to dominate in luminous quasars, growing observational evidence demonstrates that even relatively low-power radio jets can efficiently couple to the surrounding ISM \citep[see][for a recent review]{mukherjee25}, producing shocks and driving multi-phase outflows on galactic scales \citep{vm17,jarvis19,cra22,ane23,ane25, santi24, girdhar24,ruffa22,speranza24, venturi21}.

Quasars with low-to-intermediate radio luminosities -- commonly classified as radio-quiet -- constitute the majority of the quasar population detected in radio surveys \citep[e.g.][]{Kellermann1989,Condon1992,BestHeckman2012,Padovani2017}. Recent sub-arcsecond radio observations have considerably transformed our understanding of radio emission in radio-quiet AGN. Sensitive radio continuum imaging has shown that many sources previously classified as compact or unresolved actually host elongated jets, diffuse plumes, bubbles, and filamentary radio structures extending over several kiloparsecs \citep[e.g.][]{harrison14,jarvis19,jarvis21,vm17,vm21,njeri26}. The physical origin of this radio emission, however, remains debated. Proposed mechanisms include compact or low-power radio jets, AGN-driven winds, coronal or accretion-disk outflows, shocks generated as outflows interact with the surrounding ISM, and star formation within the host galaxy \citep{zakamska14,nims15,fischer18,panessa19,Smith2020,Chen23}. Disentangling these mechanisms requires sensitive, multi-frequency radio observations capable of simultaneously tracing compact nuclear emission and diffuse, low-surface-brightness synchrotron structures over a broad range of spatial scales \citep[see review by][]{panessa19}.

High-angular-resolution, multi-wavelength imaging and spectroscopy reveal that the host galaxies of radio-quiet quasars frequently exhibit disturbed gas kinematics, expanding bubbles, and galaxy-scale multiphase outflows, despite their relatively modest radio power \citep[e.g.][]{harrison14,jarvis19,cra19,vm21,ane23,ane25,venturi23, speranza24}. 
In many cases, these gaseous structures are spatially associated with compact radio emission, together with enhanced turbulence and shock-excited emission-line ratios, indicating a direct interaction between the radio plasma and the surrounding ISM \citep[e.g.][]{vm17,cra22,ane23,ane25,girdhar24}. These observations demonstrate that even relatively low-power radio jets can efficiently transfer mechanical energy into their host galaxies, driving shocks, inflating cavities, and accelerating gas on kiloparsec scales \citep[e.g.][]{jarvis19,cra22,ane23}. Consequently, low-to-moderate-power radio jets may play an important role in AGN feedback on both galactic and circumgalactic scales, even in systems where radiative-mode feedback is expected to dominate.

%%%%%%%%%%%%%%%%%%%%%%%%%%%%%%%%%%%%%%%%%%%%%%%%%%%%%%%%%%%%%%

\begin{table*}
\caption{Main properties of the quasars.}
\setlength{\tabcolsep}{3.5pt}
\centering
\begin{tabular}{lccccccccccccc}
\hline
\hline
SDSS ID  	& Short       &      z  & D$_{\rm L}$ &   Scale   &  log L$_{\rm [OIII]}^{\rm corr}$  & log L$_{\rm bol}$ & log$\frac{L_{\rm bol}}{L_{\rm Edd}}$ & log L$_{\rm 1.4GHz}$ & log M$_{\rm*}$ &  SFR &  Galaxy \\
           & Name            &    SDSS	      & (Mpc) &(kpc/\arcsec) & (L$_{\rm \sun}$)	  & (erg/s) & &  (W/Hz) &(M$_{\rm \sun}$) & \mout & Morph. \\
\hline

J005230.59-011548.4   &   J0052  & 0.1348  & 635   &  2.390   &  8.66  &   44.90   & -0.75  & 22.98  &  10.8  & 3.02    &  L, UD \\
J084135.09+010156.3   &   J0841 &   0.1106  & 513   &  2.015   &  9.44  &   45.68 & -0.56  & 23.08  & 11.1   &  1.78   &  E, Pre \\
J115245.66+101623.8 &   J1152 &     0.0699  & 315   &  1.335   &  8.94  &   45.18 & -0.72  & 22.67  & 10.8   &   7.76  &  E, Post \\

\hline	  
\end{tabular}	

\tablefoot{The values of L$_{\rm bol}$ were derived from the extinction-corrected [OIII] luminosities from \citet{kong18}, listed in Col. 5, multiplied by the factor of 474 from \citet{lamastra09}. Eddington ratios taken from \citet{kong18}. The rest-frame radio luminosities were calculated from integrated FIRST fluxes \citep{becker95}, assuming a spectral index $\alpha$=-0.7, and the stellar masses and SFRs were taken from \citet{bessiere24}. Morphological types from \citet{pierce23}: elliptical
– E; lenticular – L; disturbed: Pre-coalescence - Pre, Post-coalescence - Post, undistubed - UD. }
\label{tab:main}
\end{table*}

Obscured quasars, such as the type~2 quasars (QSO2s) studied in this work, are thought to represent a dust-enshrouded phase of quasar evolution during which the central engine is hidden by large amounts of gas and dust until feedback from outflows and/or radiation progressively clears the surrounding material, eventually revealing an unobscured type~1 quasar \citep{sanders88,hopkins08,hickox09, cra26}. Understanding the origin of the radio emission in these systems is therefore crucial for establishing how mechanical feedback operates during this evolutionary stage and whether compact jets, AGN-driven winds, or both contribute to disrupt the ISM.

In this paper, we present an analysis of the radio continuum emission in a pilot sample of three QSO2s belonging to the Quasar Feedback (\hyperlink{https://research.iac.es/galeria/cristina.ramos.almeida/qsofeed/}{QSOFEED}) program. We use new Karl G. Jansky Very Large Array (VLA) A-configuration observations at 1.4\,GHz and 6\,GHz, providing angular resolutions of approximately $1\farcs5$ and $0\farcs35$, respectively. The combination of deep L-band observations, sensitive to diffuse synchrotron emission, and higher-resolution C-band imaging, which can resolve more compact radio structures, enables us to investigate the morphology, extent, and spectral properties of the radio continuum over a broad range of physical scales.

The sample and observations are described in Section~\ref{sec:data}. The radio continuum morphology, flux densities, sizes, and spectral index maps are presented in Section~\ref{sec:results}. In Section~\ref{sec:discussion}, we investigate the origin of the radio emission and discuss its connection with the host-galaxy properties and the evolutionary stage of the quasars. Our conclusions are summarized in Section~\ref{sec:sum}. Throughout this paper we adopt a flat $\Lambda$CDM cosmology with $H_{0}=70$\,km\,s$^{-1}$\,Mpc$^{-1}$, $\Omega_{\rm M}=0.3$, and $\Omega_{\Lambda}=0.7$. Radio spectral indices are defined as $S_{\nu}\propto\nu^{\alpha}$, where $S_{\nu}$ is the flux density at frequency $\nu$.

\section{Sample selection and observations}\label{sec:data}

This work forms part of the QSOFEED project \citep{cra22,cra25, pierce23,bessiere24, speranza24, holden26}, a multi-wavelength programme aimed at investigating the impact of AGN feedback on the central regions of nearby luminous QSO2s. The parent sample consists of 48 QSO2s drawn from the compilation of narrow-line AGN presented by \citet{reyes08}. Targets were selected exclusively based on their optical properties, namely their high [O III] luminosities ($L_{\rm [O\,III]} > 10^{8.5}\,L_{\odot}$) and low redshifts ($z < 0.14$), corresponding to the brightest and closest obscured quasars in the local Universe. No radio information was used in the sample selection. The resulting galaxies span stellar masses of $10^{10.7}$--$10^{11.6}\,M_{\odot}$. The redshift limit was chosen to ensure the detectability of the H$_2$ 2.12 $\mu$m emission line from the ground, enabling detailed studies of the molecular gas phase in the near-infrared \citep[e.g.][]{cra17,cra19,speranza22,mavi25,cezar26}.

Over the past few years, the QSOFEED sample has been extensively characterized across multiple wavelengths. The ionized outflow properties and stellar populations of the full sample are presented in \citet{bessiere24}, while optical imaging studies reveal that the host galaxies are predominantly associated with disturbed morphologies and galaxy interactions \citep{pierce23}. Follow-up observations with the Atacama Large Millimeter/submillimeter Array (ALMA) have provided detailed constraints on the molecular gas content and kinematics of a subset of six QSOFEED galaxies \citep{cra22,ane25}. By combining these submillimeter observations with archival VLA radio continuum data from \citet{jarvis19}, \citet{ane23} and \citet{ane25} found evidence for jet-driven feedback on galactic scales, with radio structures interacting with the ISM and driving molecular outflows in these quasars. However, for the vast majority of the QSOFEED sample, the available radio information remains limited to integrated flux density measurements from the Faint Images of the Radio Sky at Twenty-centimeters \citep[FIRST;][]{becker95} survey. Deep, multi-frequency, high-angular-resolution %dedicated 
radio continuum observations were still lacking. 

To address this limitation, we initiated a VLA observing campaign (programs 24B-307 and 26A-205; PI: Audibert) to characterize the nature of the radio emission in these optically selected quasars and investigate its connection with the feedback signatures identified at other wavelengths. The three galaxies presented in this paper, namely J0052-0115, J0841+0101, and J1152+1016, hereafter, J0052, J0841, and J1152, constitute a pilot sample of the larger program. They correspond to the only QSOFEED targets observed with VLA in both L and C bands with the most extended A configuration in our 24B-307 run, providing the highest angular resolution available. The main properties of the three selected  QSO2s are listed in Table~\ref{tab:main}.

The three quasars studied here span a representative range of properties within the QSOFEED sample. Their [O\,III] luminosities fall within the range covered by the full sample, which spans $8.5 \lesssim \log(L_{\rm [OIII]}/\mathrm{L_\odot}) \lesssim 9.4$ \citep{bessiere24}. In terms of radio power, the QSOFEED sample covers $22.3 \lesssim \log(L_{\rm 1.4GHz}/\mathrm{W\,Hz^{-1}}) \lesssim 26.2$, although most sources lie between $10^{22.5}$ and $10^{23.5} \mathrm{W~ Hz^{-1}}$. The radio luminosities of our targets fall within this range and are therefore not among the few most radio-powerful objects in the sample. Their ionized-gas kinematics are also relatively moderate, with 420$<W_{80}<$770\,\kms, compared with the much broader range of 300$\lesssim W_{80}\lesssim$2500\,\kms~ measured across QSOFEED  \citep[median value of 717\,\kms,][]{bessiere24}. Thus, our targets are not extreme in either radio luminosity or outflow kinematics, providing a useful basis for investigating the radio properties of typical, optically selected radio-quiet quasars. These properties are discussed further in Section~\ref{sec:galprop}.

\subsection{VLA data reduction} 

We present new VLA observations of three QSOFEED galaxies obtained as part of program 24B-307. The targets were observed in November and December 2024 in the A configuration in both L band (1--2 GHz) and C band (4--8 GHz), providing angular resolutions of approximately $1\farcs5$ ($\sim$2--3.6\,kpc) and $0\farcs35$ ($\sim$0.47--0.84\,kpc), respectively. %These three sources constitute the only galaxies in the current programme observed in both frequency bands and therefore form the pilot multi-band sample analysed in this work.

The observations followed a standard calibration strategy. Each scheduling block included observations of a bandpass/flux density calibrator for approximately 10 minutes, followed by alternating scans of the target and a nearby complex gain calibrator to track amplitude and phase variations. Typical complex gain calibrator scans lasted $\sim$3 min, including telescope slew times. The calibrators were selected from the VLA calibrator database using the Proposal Submission Tool and are listed in Table~\ref{tab:radio-obs}.

The raw visibility data were calibrated using the Common Astronomy Software Applications package \citep[CASA,][]{casa} and the standard VLA calibration pipeline version 6.6.1-17. Additional manual flagging was performed to remove data affected by clear amplitude spikes, primarily in some of the L-band spectral windows. Imaging was performed using the \texttt{tclean} CASA task. For the C-band data, we adopted Briggs weighting with a robustness parameter of 0.5, providing a compromise between angular resolution and sensitivity. The high signal-to-noise (S/N) ratio achieved in C band allowed us to perform self-calibration, improving the image quality and dynamic range. For the L-band data, natural weighting was adopted to enhance sensitivity to diffuse radio emission, and no self-calibration was applied due to the limited signal-to-noise.

The final images reach root-mean-square (rms) noise levels of $10$--$30~\mu\mathrm{Jy\,beam^{-1}}$ in L band and $7$--$9.6~\mu\mathrm{Jy\,beam^{-1}}$ in C band. The corresponding synthesized beam sizes are approximately $1\farcs5$ and $0\farcs35$, respectively. The calibrators used during the observations, the achieved image sensitivities, and synthesized beam parameters for each target are summarized in Table~\ref{tab:radio-obs} in Appendix~\ref{ap:VLA}.

\begin{figure*}
    \centering
    \includegraphics[width=17cm]{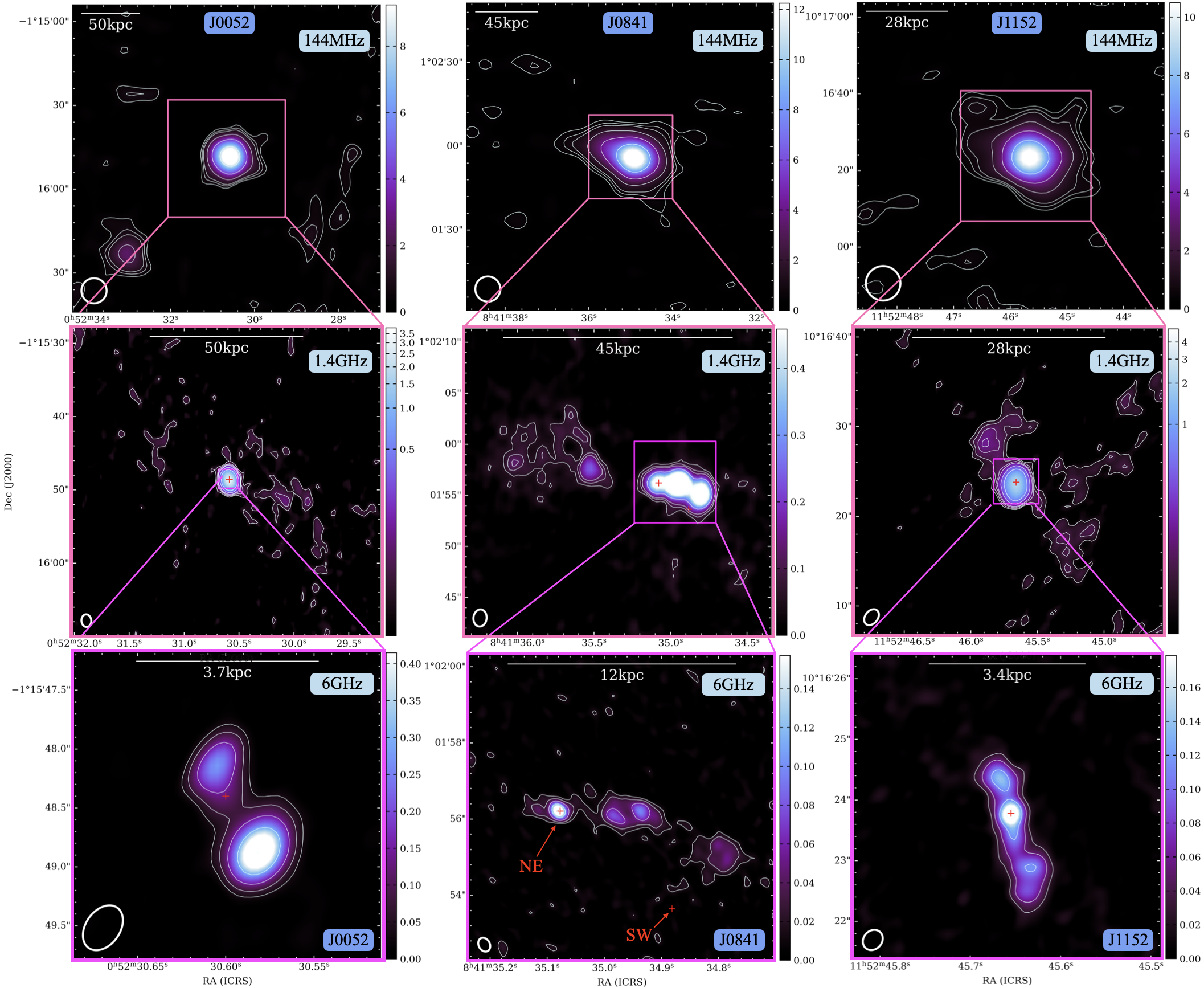}
    \caption{Multi-band LoTSS and VLA observations of the pilot sample. The top panels show the 144\,MHz LoTSS images, the middle panels show the 1.4\,GHz continuum images (L-band), and the bottom panels the 6\,GHz images (C-band) of J0052 (left), J0841 (middle), and J1152 (right). The pink boxes displayed in the LoTSS images represent the zoom in field of view of L-band images, and the magenta boxes in the L-band images correspond to the zoom-in field of view shown for the C-band presented in the bottom panels. The corresponding synthesized beam sizes are indicated as a white ellipse in the bottom left corner of each panel. The contour levels are shown as 2$^n\times \sigma_{\rm rms}$, for $n$=1,2,...,6. A physical scale bar is indicated by the white bar on top of each panel. The red crosses indicate the optical nuclear position. In the case of J0841, the double nucleus is indicated. Our deep VLA observations reveal extended diffuse emission in the $\sim$1\farcs5 resolution 1.4\,GHz continuum and the presence of small-scale jets in the 6\,GHz data at a $\sim$0\farcs3 resolution. The colorbars indicate the intensities in mJy beam$^{-1}$ units. North is up and east is to the left.}
    \label{fig:2band}
\end{figure*}

\subsection{LoTSS data}

We include data from the LOw-Frequency ARray (LOFAR) Two-metre Sky Survey (LoTSS) data release~3\footnote{retrieved from \url{https://lofar-surveys.org/dr3.html}} \citep{shimwell26}. We downloaded the high-resolution products, which typically have an angular resolution of $\sim6\arcsec$. However, because the three quasars have declinations below $10^\circ$, the corresponding mosaics have a resolution of $\sim9\arcsec$ and typical rms sensitivities of $\sim220\,\mu$Jy\,beam$^{-1}$. These observations provide an additional constraint on the radio continuum emission and complement our VLA L- and C-band data, extending the frequency coverage of our multi-band radio analysis towards lower frequencies.

%%%%%%%%%%%%%%%%%%%%%%%%%%%%%%%%%%%%%%%%%%%%%%%%%%%%%%%%%%%%%%
\section{Results}\label{sec:results}

The multi-band radio continuum maps obtained as part of our VLA observing campaign in its most extended A configuration are shown in Figure~\ref{fig:2band}, together with the lower frequency LoTSS data. The 6\,GHz and 1.4\,GHz images achieve angular resolutions of $\sim0\farcs35$ and $\sim1\farcs5$, respectively. In the following, we describe the radio morphologies and present the measured flux densities %brightness temperatures
and radio spectral indices of the three quasars.

\begin{table*}
\caption{Radio continuum properties measured from the VLA and LoTSS images.}
\label{tab:radio_prop}
\setlength{\tabcolsep}{4pt}
\centering
\begin{tabular}{lccccc|cccccc|c}
\hline\hline
Source & $S_{\rm C}$ & $S_{\rm C}^{\rm peak}$ & Size$_{\rm C}$ & PA$_{\rm C}$ & $P_{jet}$ &
$S_{\rm L}$ &
$S_{\rm L}^{\rm peak}$ &
Size$_{\rm L}$ &
PA$_{\rm L}$ &
$S_{\rm 144MHz}$\\
 &
(mJy) &
(mJy beam$^{-1}$) &
(kpc) &
($^\circ$) &
($10^{43}\rm erg~s^{-1}$)
&
(mJy) &
(mJy beam$^{-1}$) &
(kpc) &
($^\circ$) &
(mJy)\\
\hline
J0052 &
$1.06 \pm 0.14$ &
0.590 &
3.8 &
26 &
4.4 &
$4.53 \pm 0.39$ &
2.960 &
74.8 &
53 &
32.5 $\pm$ 2.7 \\

J0841 &
$0.732 \pm 0.010$ &
0.225 &
12.2 &
75 &
3.1 &
6.98 $\pm$ 0.15 &
1.206 &
45.2 &
72 &
31.1 $\pm$ 3.2\\

J1152 &
$0.878 \pm 0.012$ &
0.255 &
3.9 &
16  &
2.1 &
$5.86 \pm 0.30$ &
2.260 &
25.6 &
33 &
19.8 $\pm$ 2.3\\
\hline
\end{tabular}

\tablefoot{Integrated flux densities ($S$) and peak brightness ($S^{\rm peak}$) measured from the C-band (6\,GHz) and L-band (1.4\,GHz) radio images. Source sizes were measured as the maximum angular extent of the radio emission at the 2$\sigma$ contour level, following a similar approach to that adopted by \citet{jarvis21} for extended radio emission. PA gives the position angle of this axis, measured east of north. We include the jet power estimates using the high resolution C-band integrated flux densities, as described in Sec.~\ref{sec:alphas}.}
\end{table*}

\subsection{Radio continuum properties and morphologies}

\begin{figure*}
    \centering
    \includegraphics[width=17cm]{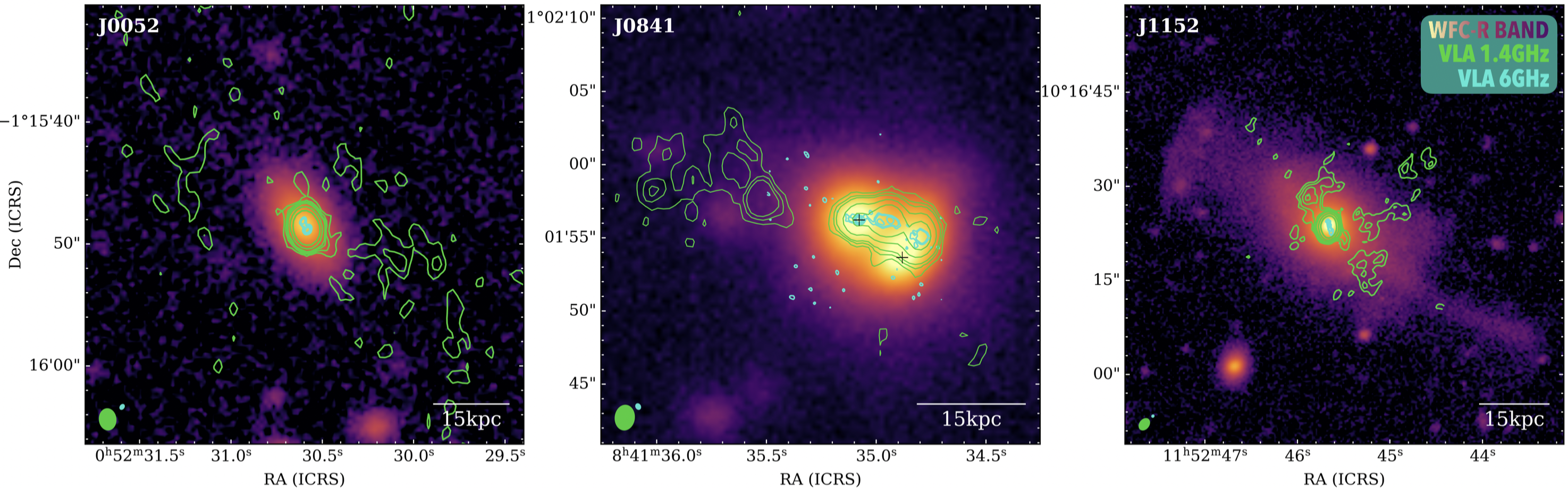}
    \caption{The optical and radio continuum images of the three quasars. To compare how the radio morphologies relate to the optical images of the host galaxy, we show the 1.4\,GHz (green contours) and 6\,GHz (turquoise contours) overlaid on the color-coded WFC/INT r-band images from \citet{pierce23}. The synthesized beam sizes are indicate as the according color ellipses at the bottom left corner. The white bar at the bottom right corners indicates the 15\,kpc physical scale. J0052 (\textit{left}) shows a seemingly undisturbed elliptical morphology with radio contours extending beyond the host galaxy, while J0841 (\textit{middle}) has a double nucleus that does not fully coincide with the radio hot spots. J1152 (\textit{right}) exhibits tidal tails reaching up to $\sim$37\arcsec($\sim$50\,kpc) from the nucleus, these large interaction structures due to a past merger episode extend further than the radio contours.}
    \label{fig:optical}
\end{figure*}

The radio continuum properties measured from the VLA images are summarized in Table~\ref{tab:radio_prop}. The integrated flux densities were determined by summing the radio emission enclosed within the 2$\sigma$ contour, corresponding to the first contour level shown in  Figure~\ref{fig:2band}. At 6\,GHz, the integrated flux densities range from 0.73 to 1.06\,mJy, with peak flux densities between 0.23 and 0.59\,mJy\,beam$^{-1}$. At 1.4\,GHz, the integrated flux densities are significantly higher than those measured at 6\,GHz, spanning 4.53--6.98\,mJy and exceeding the 6\,GHz values by factors of $\sim4.3$--$9.5$. The corresponding peak flux densities range from 1.21 to 2.96\,mJy\,beam$^{-1}$.  To compare the radio emission with the morphology of the host galaxies, we also show the VLA radio contours overlaid on the WFC/INT optical images presented by \citet{pierce23} in Figure~\ref{fig:optical}. The comparison between the radio and optical morphologies is discussed in Section~\ref{sec:evol}.

Because all three quasars exhibit resolved and, in some cases, complex extended radio emission, fitting the sources with a single two-dimensional Gaussian would not provide a representative characterization of their morphology. Instead, we adopted a method similar to that used by \citet{jarvis21} for extended radio sources. The integrated flux densities were measured by summing the emission enclosed within the 2$\sigma$ contour, corresponding to the first contour level displayed in Figure~\ref{fig:2band}. The source size was defined as the maximum angular extent of the radio emission measured along the same 2$\sigma$ contour. The position angle (PA) was determined from the orientation of this axis, measured east of north.

The low-frequency 144\,MHz LoTSS images, shown in the top-row panels of Figure~\ref{fig:2band}, reveal distinct morphological features in the three sources. J0052 (left panel) exhibits bright, compact radio emission, with an integrated flux density of $32.5\pm2.7$\,mJy. A separate radio source is detected in the field of view, located at a projected distance of $\sim51\arcsec$ ($\sim$122\,kpc) southeast of J0052. This source is not physically associated with J0052, as it is identified as a quasar at $z\sim1.5$ in the SDSS DR14 quasar catalogue \citep{jin23}. J0841 (middle panel) shows a bright central component accompanied by faint extended emission, traced by the low-level contours, extending toward the northeast, with an integrated flux density of $31.1\pm3.2$\,mJy. Similarly, J1152 (right panel) displays a bright core with faint emission extending toward the northeast, with an integrated flux density of $19.8\pm2.3$\,mJy. The faint structures detected in J0841 and J1152 are resolved in our high-resolution L-band images (middle-row panels of Figure~\ref{fig:2band}), as described below.

The 1.4\,GHz continuum maps in the middle-row panels of Figure~\ref{fig:2band} show bright cores and diffuse emission extending up to a few tens of kpc scales. J0052 presents the largest emission among the sample, with faint blobs distributed in a biconical structure extending up to 74.8\,kpc along a PA of 53$^\circ$ (left panel). In the middle panel, we display the 1.4\,GHz image of J0841, which reveals a bright core with three bright hotspots, and the NE optical nucleus coincides with the eastern blob.  Interestingly, as already pointed by \citet{vm21}, the SW optical nucleus do not coincide with the other radio blobs, and it is offset around 2\arcsec south of the most western radio knot. There is also an extended plume oriented northeast of the core. The total size is 45.2\,kpc at a PA=72$^\circ$. J1152 also shows a bipolar distribution of the diffuse radio emission at 1.4\,GHz,  shown in the right panel, with a total size of 25.6\,kpc and a PA=33$^\circ$.

The 6\,GHz continuum maps shown in the bottom-row panels of Figure~\ref{fig:2band} reveal resolved jet-like radio structures on kiloparsec scales. The unresolved core of J0052 in L-band is now resolved at $\sim$0\farcs35 ($\sim$0.84\,kpc) resolution and exhibits a double-peak morphology, with a bright central component and elongated emission extending over 3.8\,kpc (1\farcs59) along a PA of 26$^\circ$ (left panel), similar to the radio emission of the Teacup \citep{harrison15,jarvis19,ane23}. The 6\,GHz image of J0841, displayed in the middle panel, shows the most extended radio structure in C-band in the sample, with emission reaching 12.2\,kpc along a PA of 75$^\circ$. While the L-band shows the three blobs, the C-band observation reveals a more collimated structure with four peaks, with the brightest one on the most eastern side, corresponding to the optical NE nucleus (red cross). Finally, J1152 presents resolved elongated emission, with a bright core and another two peaks extending over 3.9\,kpc at a PA of 16$^\circ$ (right panel), which could not be resolved in the L-band. 

Together, the multi-frequency analysis demonstrates the importance of combining observations spanning a broad range of frequencies, angular resolutions, and surface-brightness sensitivities. At 144\,MHz, the LoTSS data already hint at extended or elongated radio emission in some of the sources, which is subsequently resolved in greater detail by our higher-resolution L-band observations. The C-band data further resolve compact kpc-scale jet-like structures. By combining the LoTSS, L-band, and C-band observations, we can therefore trace the radio continuum emission across a broad range of spatial scales and structures in these galaxies.

\begin{figure*}
    \centering
    \includegraphics[width=17cm]{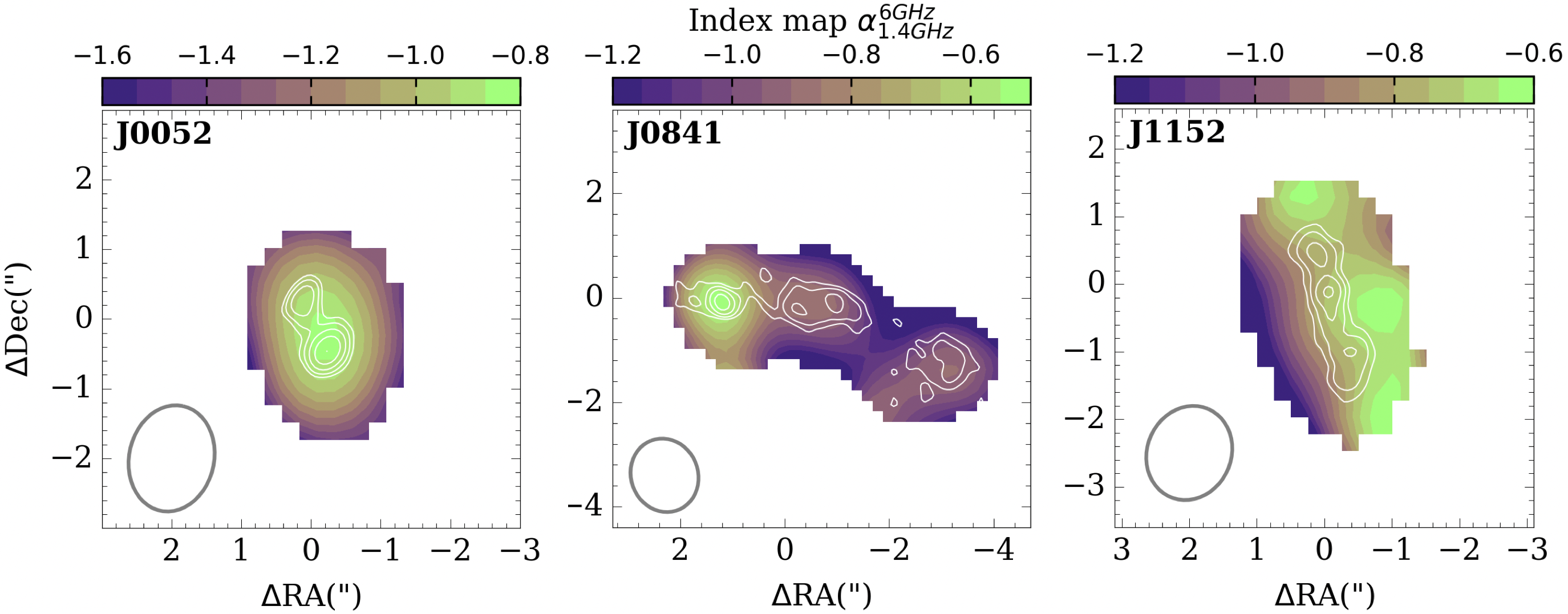}
    \caption{Spatially resolved spectral index maps, $\alpha^{6GHz}_{1.4GHz}$. The 6\,GHz VLA maps were convolved to the coarser resolution of the 1.4\,GHz observations. The size of the synthesized convolved beam of the spectral maps is indicated by the gray ellipses in the bottom left of each panel. The high-resolution 6\,GHz maps are overlaid as white contours for guidance. The three targets present steep indices, indicating the presence of AGN shocks or jets.}
    \label{fig:alpha}
\end{figure*}

\begin{figure*}
    \centering
    \includegraphics[width=17cm]{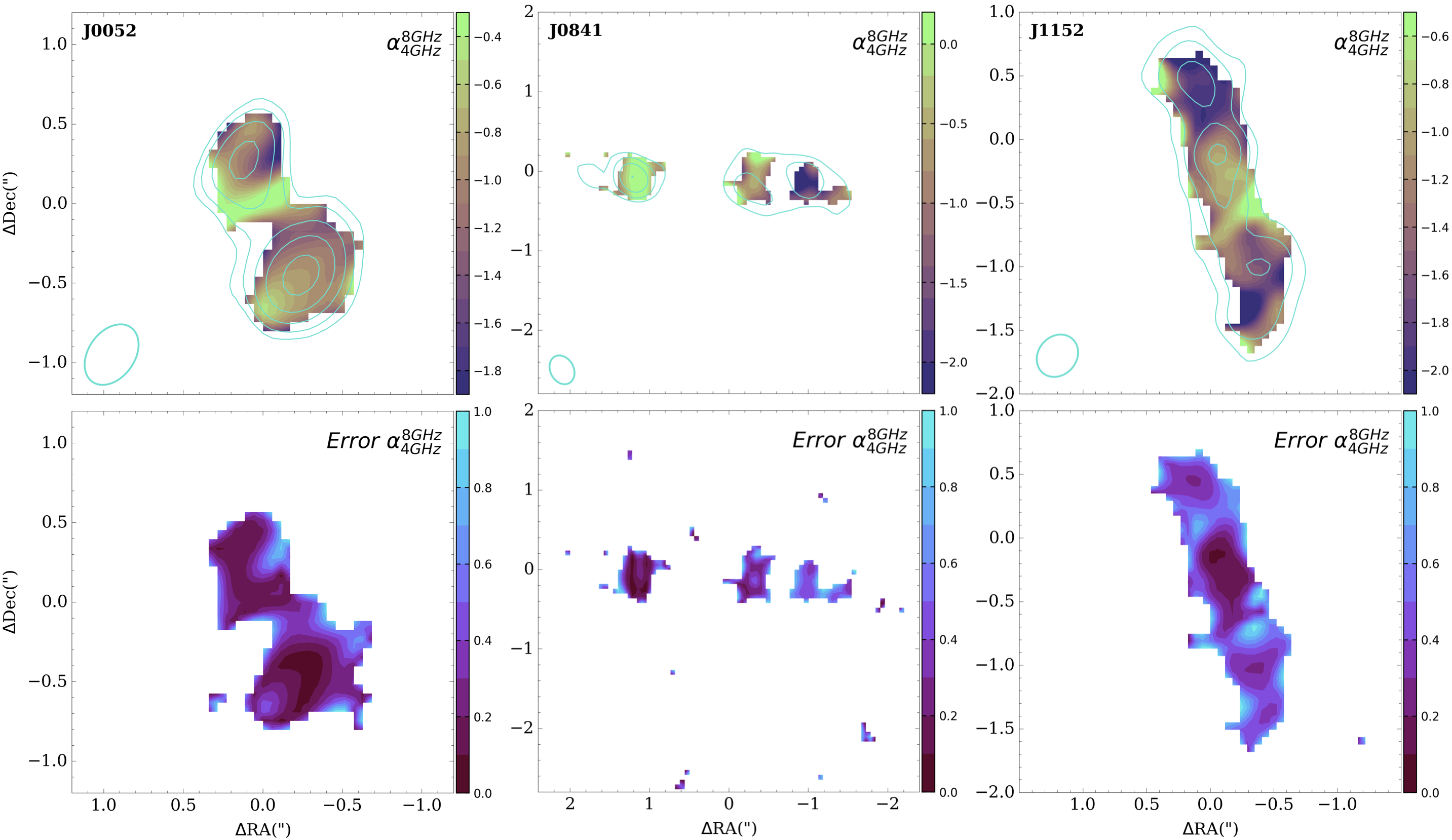}
    \caption{Spatially resolved in-band (4-8\,GHz) spectral index maps, $\alpha^{8GHz}_{4GHz}$ (\textit{top panels}), and respective errors (\textit{bottom panels}). The 6\,GHz VLA maps are overlaid for guidance as turquoise contours on the top panels, together with their synthesized beam sizes, indicated by the ellipses in the bottom left corner. The in-band spectral index maps confirm the steep slopes, as already suggested by the \acl maps in Fig.~\ref{fig:alpha}, with the exception of the flat index around the NE nucleus of J0841 (middle panels), that confirms the presence of the AGN core.}
    \label{fig:inband-alpha}
\end{figure*}

\subsection{Spectral index maps}\label{sec:res_alphas}

The radio continuum emission in "radio-quiet" AGN can be produced by a wide range of possible mechanisms, from host galaxy scales down to the innermost region near the SMBHs: star formation, AGN-driven winds, free-free emission from photo-ionized gas, low power jets, and accretion disc coronal activity \citep{panessa19}. 
Spectral index maps combined with radio morphologies provide a powerful approach to determining the nature of the radio emission. We followed the flowchart proposed by \citet{panessa19} to interpret our radio continuum observations. If the radio emission is resolved at arcsecond scales, a spectral index of $\alpha\sim$-0.1 indicates free-free emission. In cases for which the spectral index is steep ($\alpha\lesssim$-0.5), the morphology can provide clues on the possible origin: a biconical emission indicates outflows, jets or gas along the photoionization cones, while diffuse and clumpy "host-like" emission points towards star formation processes.

In Figure~\ref{fig:alpha}, we present the spatially resolved spectral index maps of the three targets.  We used the convolved 1.4\,GHz and 6\,GHz radio images to calculate the spectral index slope. Further details on the maps and convolution are given in Appendix~\ref{ap:alpha}. The original high-resolution 6\,GHz data is overlaid as white contours for reference. The spatially resolved \acl maps in Figure~\ref{fig:alpha} show values ranging from -0.5 to -1.6. In the case of J0052 (left panel), the maps show values ranging from -1.6$<$\acl$<$-0.8, with a median value of -1.1 and values between -1.0$<$\acl$<$-0.8 across the high-resolution 6\,GHz contours. For J0841 (middle panel), the values range from -1.5$<$\acl$<$-0.5, with a median of -1, with the less steep slopes of $\sim$-0.5 around the brightest blob at east, as shown by the white contours of the high-resolution 6\,GHz data. The \acl maps of J1152 (right panel) show a median value of -0.8 and span between -1.3$<$\acl$<$-0.6. The implications of the steep spectral indices measured for the three targets (-1.6$\lesssim$\acl$\lesssim$-0.5) are discussed in Section~\ref{sec:alphas}.

We also investigate the spatially resolved in-band spectral index in C-band (4--8\,Ghz), see Appendix~\ref{ap:alpha} for details. Figure~\ref{fig:inband-alpha} shows the resulting spectral index maps in the top panels, with the corresponding uncertainties in the spectral index estimates shown in the bottom panels. The mean spectral indices are $\alpha\sim-$1.0 for J0052, $\alpha \sim -0.8$ for J0841, and $\alpha \sim -1.4$ for J1152. These values are broadly consistent with those derived from the integrated \acl measurements discussed above, although the in-band spectral indices are generally slightly steeper. An important exception is the NE nucleus of J0841, which exhibits a flat-spectrum core ($\bar\alpha$=0.15, up to $\sim$0.4) with relatively small uncertainties (Figure~\ref{fig:inband-alpha}, middle panels), supporting its identification as an AGN nucleus. These in-band spectral index measurements should, however, be interpreted with caution, as they are derived over a relatively narrow frequency range and are affected by generally large uncertainties in some regions (Fig.~\ref{fig:inband-alpha} bottom panels). Nevertheless, their main advantage is that they preserve the high angular resolution of the C-band observations, allowing us to investigate spatial variations in the spectral properties of the radio emission.

The integrated spectral indices between the LoTSS 144\,MHz and FIRST 1.4\,GHz measurements are $\alpha_{144\mathrm{MHz}}^{1.4\mathrm{GHz}}=-1.2$, $-0.8$, and $-0.6$ for J0052, J0841, and J1152, respectively. These values indicate steep-spectrum radio emission and are broadly consistent with the spectral-index measurements derived from the higher-resolution VLA observations.

%%%%%%%%%%%%%%%%%%%%%%%%%%%%%%%%%%%%%%%%%%%%%%%%%%%%%%%%%%%%%%
\section{Discussion}\label{sec:discussion}

\subsection{Radio emission and host galaxy properties}\label{sec:galprop}

\begin{figure}[ht]
\resizebox{\hsize}{!}{\includegraphics{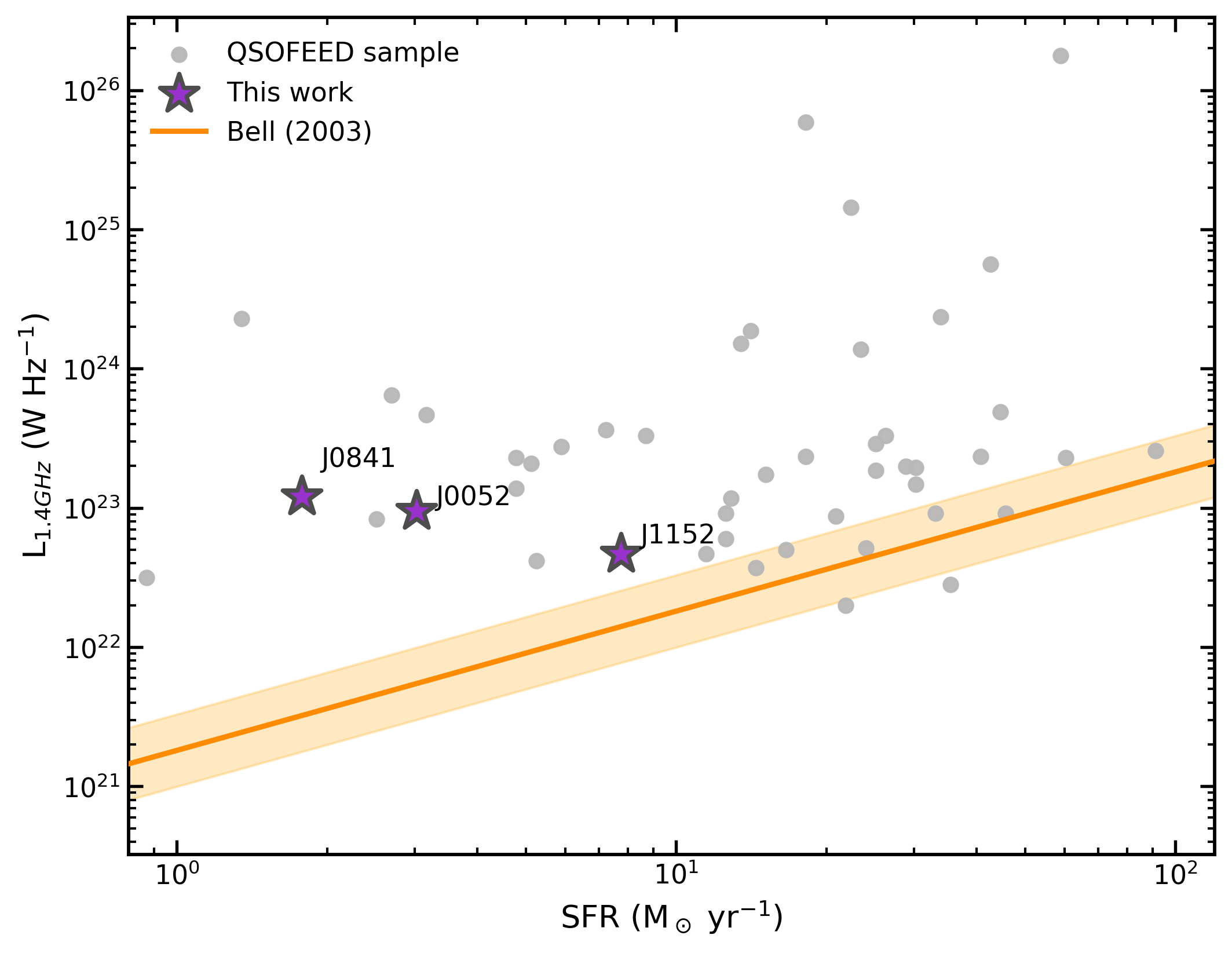}}
\caption{Radio luminosity at 1.4\,GHz ($L_{1.4\,\mathrm{GHz}}$, in W\,Hz$^{-1}$), derived from
FIRST survey flux densities, as a function of SFR, in $M_\odot\,\mathrm{yr}^{-1}$. The SFR values are taken from the stellar population synthesis modelling of optical SDSS spectra \citet{bessiere24}. Grey circles show all quasars from the QSOFEED sample, while purple star symbols highlight the three targets analysed in this work. The solid orange line shows the radio--SFR relation from \citet{bell03}, and the shaded region indicates the $\pm0.26$ dex intrinsic scatter associated with this calibration. Most sources lie significantly above the star-formation relation, indicating that their radio emission is likely
dominated by AGN-related processes rather than star formation.}
 \label{fig:SFRxradio}
\end{figure}

Based on the FIRST 1.4\,GHz flux densities, the QSOFEED galaxies span a wide range of radio luminosities, 22.3$ < \log L_{1.4\mathrm{GHz}} (\mathrm{W\,Hz^{-1}}) < 26.2$ \citep{pierce23,bessiere24}. Only three objects have $\log L_{1.4\mathrm{GHz}} (\mathrm{W\, Hz^{-1}}) > 25$, and are considered as "radio-loud". But despite the fact that most of the sample is classified as "radio-quiet", the majority of the galaxies exhibit a radio excess relative to the far-infrared (FIR)--radio correlation of star-forming galaxies \citep[Figure ~\ref{fig:SFRxradio}, ][]{bell03}, suggesting that AGN-related processes make a significant contribution to their radio continuum emission. It is noteworthy that the SFRs of the QSOFEED sample derived by \citet{bessiere24} and shown in Fig.~\ref{fig:SFRxradio} were estimated from spectral synthesis modelling of the SDSS optical spectra, and not based on FIR as the SFR--radio relations from \citet{bell03}. The three sources presented in this work are highlighted with purple stars in Figure~\ref{fig:SFRxradio} and are positioned above the SFR--radio relation, indicating a radio excess.

\begin{figure}[ht]
\resizebox{\hsize}{!}{\includegraphics{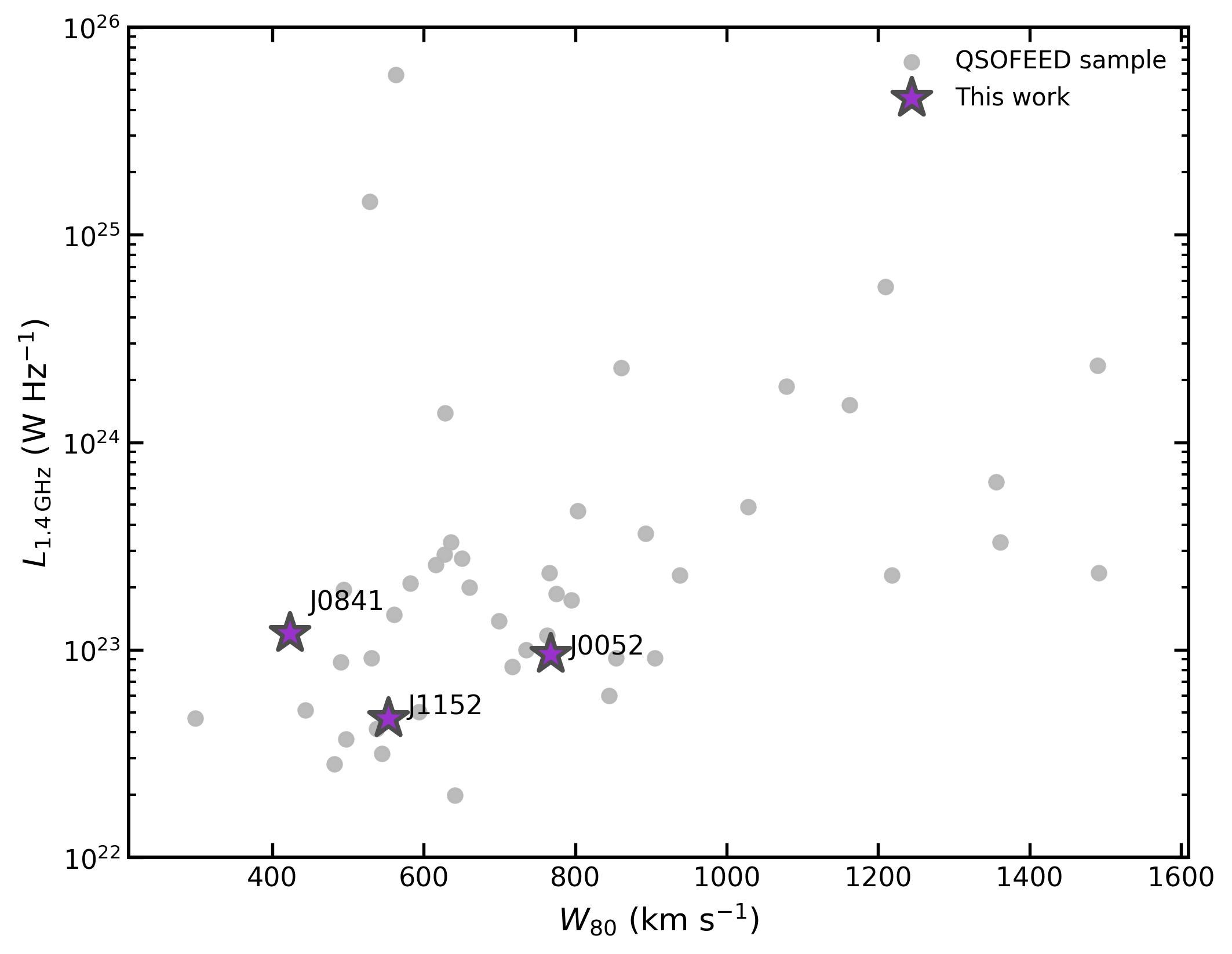}}
\caption{Radio luminosity at 1.4\,GHz ($L_{1.4\,\mathrm{GHz}}$, in W\,Hz$^{-1}$) as a function of the [O\,III] emission-line width $W_{80}$ (in km\,s$^{-1}$). The $W_{80}$ measurements are taken from the [O\,III] kinematic analysis of \citet{bessiere24}. Symbols are the same as in
Fig.~\ref{fig:SFRxradio}.}
 \label{fig:w80xradio}
\end{figure}

Statistical studies have shown that AGN with higher radio luminosities tend to exhibit more disturbed ionized-gas kinematics \citep{mullaney13,zakamska14,escott25}. In particular, AGN with $\log L_{1.4\mathrm{GHz}} > 23~\mathrm{W Hz^{-1}}$ are approximately five times more likely to display [O\,III] emission-line profiles with $\mathrm{FWHM} > 1000~\mathrm{km\,s^{-1}}$ than sources with lower radio luminosities \citep{mullaney13}. Consistent with these findings, \citet{bessiere24} reported that the strongest correlations between the ionized-gas properties and the AGN and host-galaxy parameters explored for the QSOFEED sample involve $L_{1.4\,\mathrm{GHz}}$. In particular, $L_{1.4\,\mathrm{GHz}}$ correlates with both the [O\,III] line width, $W_{80}$, and the kinetic power of the ionized outflows. The [O\,III] kinematics were derived using integrated 3\arcsec apertures from SDSS spectroscopy, which correspond to extents of $\sim$4--7.2\,kpc in our three targets, and therefore represent almost global gas kinematics. Figure~\ref{fig:w80xradio} shows the distribution of the QSOFEED galaxies in the $L_{1.4,\mathrm{GHz}}$--$W_{80}(\mathrm{[O\,III]})$ plane. The three galaxies studied in this work are highlighted with purple stars and span a range of ionized-gas kinematics, with $W_{80}=423$, 553, and 767~$\mathrm{km\,s^{-1}}$ for J0841, J1152, and J0052, respectively. For comparison, the full QSOFEED sample spans a much broader range of ionized-gas line widths, with $300\lesssim W_{80}\lesssim$2500\,\kms and a mean (median) of 804 (717)\,\kms \citep{bessiere24}. J0841 exhibits relatively mild ionized-gas kinematics, with the second-lowest $W_{80}$ in the QSOFEED sample, whereas the values measured for J1152 and J0052 are closer to the typical line widths of the overall population.

\subsection{The origin of the radio emission: winds, compact jets or star formation?}\label{sec:alphas}

The radio emission detected in the three QSOFEED quasars is unlikely to be dominated by star formation. All three galaxies exhibit a radio excess with respect to the FIR--radio correlation of star-forming galaxies (Fig.~\ref{fig:SFRxradio}), indicating that star formation alone cannot account for the observed radio luminosities.  
Furthermore, the radio continuum displays morphologies that are difficult to reconcile with star formation alone. The 1.4\,GHz maps reveal biconical or plume-like emission extending over $\sim$25--75\,kpc, while the higher-resolution 6\,GHz images resolve compact jet-like structures on scales of up to $\sim$12\,kpc. Together, these results strongly suggest that the radio continuum is predominantly powered by AGN-related processes.

The radio morphologies revealed by our C-band VLA observations favor an origin associated with low-power radio jets. We estimated the jet powers ($P_{\rm jet}$) of the three QSO2s using the high-resolution 6\,GHz VLA flux densities. Assuming the median spectral index ($\alpha$=-1.1, -1.0 and -0.8, for J0052, J0841 and J1152, respectively) derived in Section~\ref{sec:res_alphas}, we extrapolated the jet contribution to the 1.4\,GHz flux density and then applied the $L_{\rm 1.4GHz}$--$P_{\rm jet}$ relation of \citet{birzan08}, following the approach adopted in \citet{ane23}. The resulting jet-power estimates are of the order of $P_{\rm jet}\sim$10$^{43}$\ergs~ and are listed in Table~\ref{tab:radio_prop}. These estimates should, however, be interpreted with caution. The scaling relations of \citet{birzan08} and \citet{cavagnolo10} were calibrated using samples dominated by more evolved radio jets hosted by more powerful radio galaxies, often located at the centres of cooling clusters, and exhibit a large intrinsic scatter ($\gtrsim$0.78\,dex). They may therefore not be directly applicable to young or confined jets on kiloparsec scales. In such systems, the jet powers inferred from these relations may represent lower limits. For example, hydrodynamical modelling of the jet--ISM interaction in IC~5063 showed that the jet power required to reproduce the observed molecular-gas disturbance was a factor of $\sim$3--10 higher than that inferred from radio-based scaling relations \citep{mukherjee18ic}. Similarly, modelling of the Teacup quasar required a jet power of $\sim$10$^{45}$\ergs to reproduce the turbulence observed in its cold molecular gas \citep{ane23}. The values derived here should therefore be regarded as indicative estimates.

In addition, the combination of compact, elongated structures at 6\,GHz and diffuse, low-surface-brightness emission recovered at 1.4\,GHz is consistent with a scenario in which the higher-frequency emission traces the inner jet, while the lower-frequency emission traces older synchrotron plasma extending to larger galactic scales. This interpretation is further supported by the steep integrated spectral indices measured for the three quasars (\acl$\sim-0.5$ to $-1.6$), indicative of optically thin synchrotron emission \citep{panessa19, meenakshi26}. Similar radio morphologies have been reported in other nearby radio-quiet AGN, where compact jets are detected despite their modest radio luminosities (e.g. \citealt{jarvis19,jarvis21,njeri26}), supporting the growing evidence that mechanically driven radio structures are common among optically selected radio-quiet quasars. 

An alternative interpretation is that the synchrotron emission is generated by shocks associated with AGN-driven winds. In this scenario, relativistic electrons are accelerated by shocks generated as the outflow propagates through the surrounding ISM, producing diffuse synchrotron emission on galactic scales \citep{zakamska14,fischer19,fischer23}. \citet{zakamska14} first proposed that the kinetic energy carried by quasar-driven winds is sufficient to power the radio emission observed in many radio-quiet AGN. \citet{nims15} predicted that shocks driven by AGN-powered galactic winds into the surrounding ISM can produce radio emission comparable to or in excess of that expected from the FIR--radio correlation of star-forming galaxies. \citet{fischer19,fischer23} argued that interactions between AGN-driven winds and the surrounding ISM can drive shocks that accelerate cosmic-ray electrons, producing \textit{in situ} synchrotron emission. In this framework, both compact and extended radio structures arise from localized shock acceleration throughout the outflow, rather than from synchrotron emission directly associated with relativistic jets.

Recent numerical simulations suggest that jets and AGN-driven winds may both contribute to the observed radio emission. \citet{meenakshi24} modelled the radio emission and polarization of wide-angle AGN-driven winds and compared their observable properties with those of jets, finding broader, cocoon-like emission structures for winds compared with the narrow spines and localized hotspots characteristic of jets. However, these differences become difficult to distinguish at low angular resolution, making morphology alone an unreliable discriminator between jets and winds. Observationally, \citet{silpa22} combined radio morphology, spectral indices, and polarimetry to distinguish between jet- and wind-driven emission in radio-quiet quasars, finding evidence favoring a jet origin and interactions between radio emission and ionized gas.

The spectral properties provide an additional diagnostic for distinguishing between different mechanisms producing synchrotron emission. \citet{meenakshi26} modeled the evolution of synchrotron-emitting cosmic-ray electrons in compact AGN jets and winds, predicting integrated spectral indices of $\alpha\sim-0.6$ for stable high-power jets, $\alpha\sim-0.9$ for low-power or kink-unstable jets, and $\alpha\sim-1$ for wind-driven outflows. The steep radio spectral indices measured for the three quasars ($\alpha_{1.4\mathrm{GHz}}^{6,\mathrm{GHz}}\sim-0.5$ to $-1.6$) are therefore inconsistent with stable, high-power jets and are more compatible with synchrotron emission dominated by aged cosmic-ray electrons associated with disrupted low-power jets, large-scale cocoons, and/or outflow-driven shocks.  Simulations of \citet{meenakshi26} further show that the radio spectra progressively steepen with increasing distance from the primary particle-acceleration sites owing to radiative losses, suggesting that the extended, low-surface-brightness emission detected in our L-band images may trace an evolved synchrotron component. In this framework, compact radio jets and AGN-driven winds do not need to be regarded as competing mechanisms, since jet--ISM interactions naturally drive shocks into the surrounding gas, producing diffuse synchrotron emission on galaxy-wide scales.

An important caveat is that the extended radio emission may persist over Myr timescales, which are longer than the typical lifetime of nuclear outflows. Thus, the diffuse L-band emission may instead trace a previous episode of AGN activity.

\subsection{Comparison of radio emission in other radio-quiet AGN samples}

Our results are broadly consistent with the recent VLA study of \citet{njeri26}, who investigated 29 optically selected, predominantly radio-quiet quasars at $z<0.2$ using sub-arcsecond observations at 1.4 and 6\,GHz. Despite occupying the low-radio-power end of their parent sample, they found widespread evidence for AGN-related radio emission: nearly one third of the quasars exhibit resolved radio structures on $\sim0.1$--20 kpc scales consistent with jets or AGN winds, while $\sim$90\% display steep radio spectra ($\alpha\lesssim-1$), indicative of optically thin synchrotron emission. Combining the radio morphology, spectral index, and brightness temperature, they concluded that at least $\sim$38\% of the sample show clear signatures of AGN-driven radio emission that cannot be explained by star formation alone. Although our pilot sample is much smaller, these results are fully consistent with the emerging picture that AGN-related synchrotron emission is common even among quasars formally classified as radio-quiet.

Two of our targets, J0841 and J1152, are also included in the sample of \citet{njeri26}, allowing a direct comparison of the radio continuum properties. Overall, the radio morphologies recovered at 6\,GHz are in excellent agreement, although we report slightly higher integrated flux densities, likely owing to differences in the imaging and deconvolution procedures, together with the slightly higher sensitivity achieved in our observations. The main differences are found at 1.4\,GHz. For J0841, our L-band image clearly recovers the morphology of the extended plume-like structure northeast of the nucleus, that was detected but unresolved in the observations of \citet{njeri26}. In the case of J1152, our deep 1.4\,GHz observations reveal a low-surface-brightness bipolar structure extending over $\sim$26\,kpc, whereas \citet{njeri26} detected only the unresolved nuclear component.

Our results can also be placed in the context of \citet{vm21}, based on a sample of 13 optically selected type~2 quasars at $z$<0.2, none of which are radio-loud. Their sample spans 1.4\,GHz radio luminosities of $\log(L_{\rm1.4GHz}/{\rm W~Hz^{-1}})\sim23.1$--$24.8$, extending to approximately 1--2 orders of magnitude higher $L_{\rm1.4GHz}$ than the targets in our pilot sample. Using 1.4\,GHz VLA observations in the A and B configurations, they found an AGN-related radio component in 11/13 quasars, spatially extended in nine of them, with structures including jets, lobes, and other extended morphologies. The maximum radio extents range from $\lesssim2$ to $\sim160$ kpc, with a mean (median) of $\sim33$ (9) kpc, excluding the exceptional $\sim$472\,kpc source J0853+38. Their results demonstrate that extended, low- to moderate-power AGN-related radio structures are present in radio-intermediate and radio-quiet QSO2s, consistent with the AGN-dominated extended radio emission also revealed by our L-band observations.

A complementary perspective is provided by results from the SUBWAYS (Supermassive Black Hole Winds in X-rays) sample of X-ray-selected, predominantly type~1 AGN \citep{amenta26}. Their VLA and LoTSS observations show that extended steep-spectrum radio emission is common among radio-quiet AGN, with six of seven sources hosting ultra-fast outflows (UFOs) showing extended radio emission, compared with four of 15 non-UFO sources. These results suggest a connection between nuclear winds and extended radio-emitting plasma, potentially produced by AGN-driven winds and/or low-power jets.

Results from the Legacy e-MERLIN Multi-band Imaging of Nearby Galaxies survey (LeMMINGs) suggest that low-luminosity AGN are the predominant manifestation of black hole activity in the local Universe, primarily in the form of compact radio cores and jets \citep{baldi18,williams26}. In contrast, 22\,GHz VLA observations of nearby, hard X-ray-selected BASS AGN by \citet{magno25} suggest that, for most radio-quiet sources, the extended radio emission is consistent with star formation after subtracting the compact radio core. This difference may partly reflect the lower radio luminosities probed by BASS compared with QSOFEED.

Overall, the prevalence of extended steep-spectrum radio emission across radio-quiet AGN selected through different methods---including X-ray-selected AGN such as the SUBWAYS sample and optically selected quasars such as the QSOFEED targets studied here and other quasar samples \citep{jarvis19,vm21,njeri26}---suggests that this phenomenon is widespread and may be associated with AGN-driven winds and/or low-power jets.

\begin{figure}
\resizebox{\hsize}{!}{\includegraphics{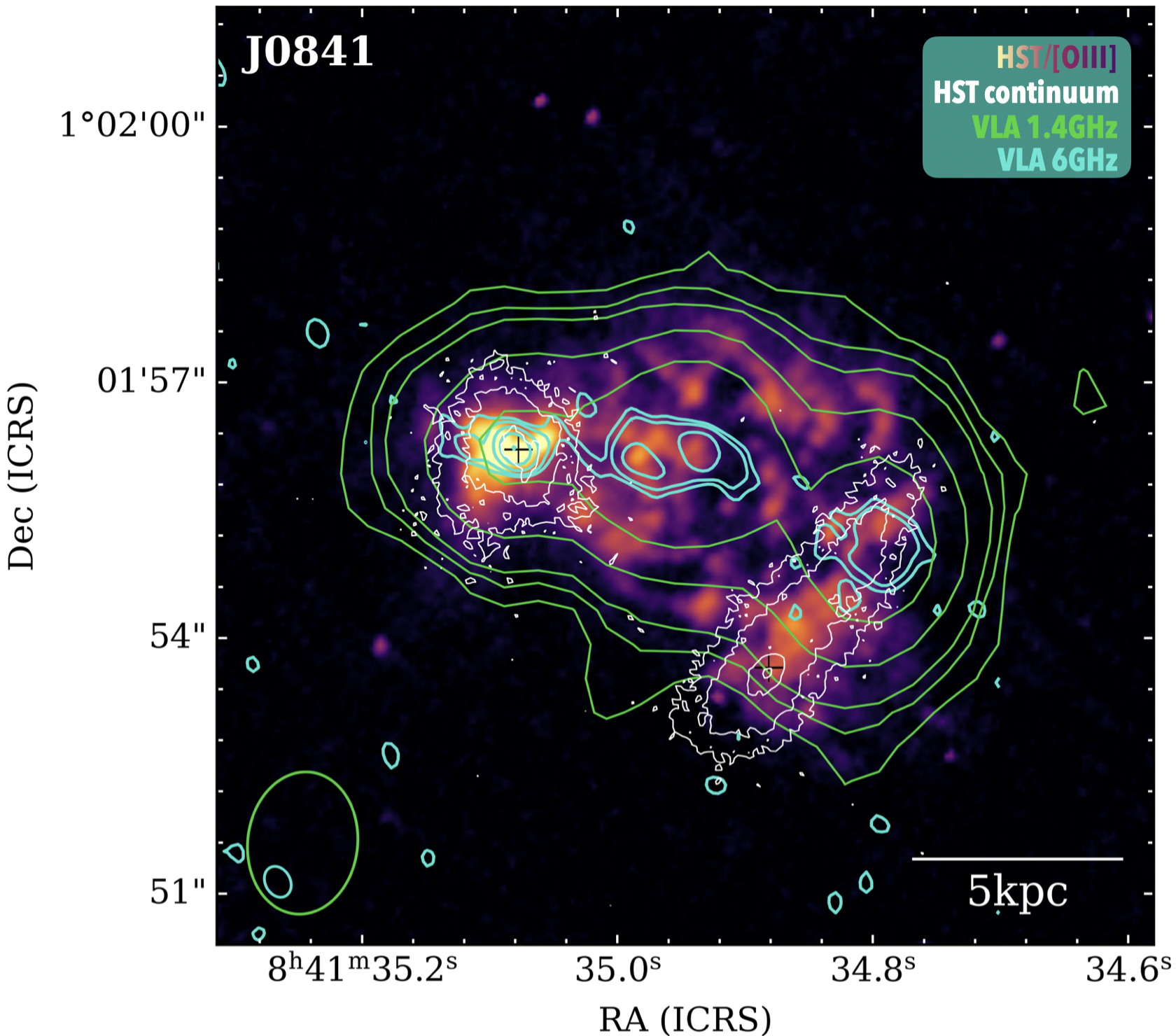}}
    \centering
    \caption{HST/[OIII] optical and radio continuum images of J0841. The HST/[OIII] colormap presented in \citet{dallagnol21}, together with the HST stellar continuum (white contours) displaying the double nuclei of J0841. The VLA radio contours are shown in green and light blue.}
    \label{fig:J0841_opt}
\end{figure}

\subsection{Evolutionary scenario}\label{sec:evol}

Obscured quasars, such as the QSO2s studied in this work, are widely thought to represent a dust-enshrouded phase of AGN evolution, during which the active nucleus remains hidden until feedback from AGN-driven outflows and/or radiation disperses the surrounding gas and dust, eventually shinning as an unobscured type~1 quasar \citep{sanders88,hopkins08,hickox09}.

Using deep optical imaging obtained with the Wide Field Camera on the 2.5\,m Isaac Newton Telescope (La Palma, Spain), \citet{pierce23} investigated the host-galaxy morphologies of the whole 48 quasar host galaxies of the QSOFEED sample. The authors classified J0052 as undisturbed, J0841 as a pre-coalescence system, and J1152 as post-coalescence. Among our three targets, J0841 was identified as one of the strongest candidates for a major merger. The optical morphologies of the host galaxies are shown in Figure~\ref{fig:optical}.

J0052 shows no clear evidence for tidal tails or other large-scale signatures of a recent interaction in the available optical imaging \citep{pierce23}, and relatively little additional information is available in the literature for this source. Nevertheless, it exhibits the most extended diffuse radio emission in our sample, with the L-band emission extending to $\sim75$\,kpc in a biconical morphology, beyond the elliptical morphology of the host galaxy, as seen in r-band imaging (see Fig.~\ref{fig:optical}, left panel).

On the other hand, J0841 has been extensively studied at multiple wavelengths \citep[e.g. ][]{greene09,dallagnol21,vm21,pierce23} and presents compelling evidence for an ongoing major merger in a dual AGN system \citep{greene11,comerford15}. The WFC/INT r-band deep optical image from \citet{pierce23} is shown in the middle panel of Figure~\ref{fig:optical}. The double nucleus can be clearly distinguished, and only the NE optical nucleus coincides with the more eastern radio continuum hot spot seen in both L and C bands. The SW nucleus is not aligned to the SW radio hot spot, it shows an offset of $\sim$2\arcsec. The plume is detected further out than the optical double-peaked morphology. 

In Figure~\ref{fig:J0841_opt}, we show high-resolution \textit{HST} continuum imaging that reveals the two nuclei, with the narrow-band \textit{HST}/[O\,III]$\lambda$5007 image displaying ionized gas distributed in a bridge connecting them \citep{storchi18,dallagnol21}. GTC H$\alpha$ imaging and VLA radio observations presented by \citet{vm21} revealed a large-scale ionized-gas bubble spatially associated with the extended radio continuum emission. The bubble broadly coincides with the central three-blob radio structure. It extends across the region connecting the two nuclei, which is also filled with strong H$\alpha$ emission in the GTC images. This spatial correspondence supports a close connection between the radio plasma and the disturbed ionized gas.

Of the three targets studied here, J1152 was the only source included in the ALMA campaign presented in \citet{cra22}. The host galaxy was not detected in CO(2-1), placing an upper limit of $M_{\mathrm{H}2}<3.7\times10^{8}\,M_\odot$ for its cold molecular gas reservoir. Although the analysis of the available \textit{HST}/ACS continuum imaging revealed no clear signatures of galaxy interactions \citep{fischer18}, the deeper Isaac Newton Telescope observations presented by \citet{pierce23} uncovered prominent stellar shells together with an extended tidal tail, providing strong evidence that the galaxy has experienced a past merger or strong gravitational interaction.

We can extend this analysis to the six QSOFEED quasars studied by \citet{ane25}, for which VLA observations at similar angular resolutions are available. According to \citet{pierce23}, J1100 and J1509 are undisturbed spiral galaxies, both showing compact radio emission at 1.4 and 6\,GHz, although higher-resolution e-MERLIN observations of J1100 reveal an elongated, jet-like structure \citep{jarvis19}. The remaining four sources have disturbed host morphologies: J1010 and J1347 are classified as pre-coalescence and J1430 and J1356 as post-coalescence systems. In radio continuum, J1010 and J1356 remain unresolved at 6\,GHz, with the latter showing extended, disturbed emission at 1.4\,GHz \citep{jarvis19}.

The only radio-loud source among these six quasars ($\log(L_{\rm 1.4GHz}/\mathrm{W\,Hz^{-1}}$)=26.30), J1347, exhibits diffuse radio emission extending to $\sim80$\,kpc \citep{stanghe05}, together with a $\sim$100 pc-scale jet detected with VLBI \citep{kellermann04,morganti13}. J1430, the Teacup quasar, hosts a compact ($\lesssim1$\,kpc) radio jet and a large-scale bubble traced by both ionized gas and 1.4\,GHz radio emission \citep{harrison15,jarvis19,ane23}. Together, these sources illustrate that compact and extended radio structures occur across different host morphologies and merger stages, with no clear correspondence between radio extent and merger classification in this modest sample.

The host-galaxy properties of QSO2s can be placed within a broader evolutionary framework linking galaxy interactions to AGN triggering and feedback. Early studies of powerful radio galaxies showed that they are preferentially hosted by interacting or merging systems, suggesting that galaxy interactions are an efficient mechanism for triggering radio-loud AGN activity \citep{cra11,cra12, Tadhunter2016}. More recently, \citet{pierce22} extended this picture to nearby type~2 quasars, showing that tidal tails, shells, bridges, and other signatures of recent or ongoing interactions are common among luminous AGN. Building on that work, \citet{pierce23} analyzed the host galaxies of the 48 QSO2s in the QSOFEED sample, finding morphological features consistent with galaxy mergers or encounters in 65\% of the hosts, compared with only 22\% of a stellar-mass- and redshift-matched non-AGN control sample. This corresponds to a factor of 3.0 higher likelihood of morphological disturbance in QSO2 hosts, demonstrating that merger signatures are also prevalent among type~2 quasars with low-to-intermediate radio luminosities, as previously shown by \citet{bessiere12}.

This picture is further supported by the analysis of \citet{araujo23}, based on a sample of 436 QSO2s at $z$<0.3, which revealed an excess of host-galaxy asymmetry compared with a matched non-AGN control sample. Their results favour a scenario in which close galaxy interactions, with companion separations comparable to the host-galaxy radius, are the dominant trigger of nuclear activity in local QSO2s. Together, these studies suggest that galaxy interactions play an important role in fuelling AGN activity over a broad range of radio powers and may also be linked to the onset of radio-emitting feedback episodes.

In this context, the diversity of host-galaxy morphologies within our sample---from undisturbed to pre- and post-coalescence merger/interacting systems ---demonstrates that extended AGN-related radio structures are present in systems occupying different host interaction stages. Thus, the extended radio emission identified here is not confined to a particular stage of galaxy interaction, but is found in hosts ranging from apparently undisturbed systems to ongoing and post-merger systems. While this diversity is consistent with a possible connection between galaxy interactions, AGN triggering, and radio-emitting feedback, establishing a temporal evolutionary sequence, or determining whether repeated episodes of radio activity occur throughout the merger process, will require analysis of the complete QSOFEED sample. A comprehensive investigation connecting the radio properties with the optical morphologies of the full sample will be presented in a forthcoming paper.

The interpretation of type~2 quasars as an evolutionary phase should also be considered alongside orientation-based AGN unification scenarios \citep{antonucci93,urry95,cra17nature}. In support of the latter, \citet{njeri26} found that extended radio structures occur more frequently in type~2 than type~1 sources across their full quasar sample (52\% versus 32\%). At the highest radio luminosities, type~1 sources are more often core-dominated, with higher brightness temperatures and flatter spectral indices, than type~2 sources, broadly consistent with orientation-dependent differences between the two AGN types. Our results, together with the growing evidence from other quasar samples, highlight the need to consider both the evolutionary state of the host galaxy and the properties of the AGN when interpreting the radio emission of type~2 quasars.

\subsection{Radio spectral indices in the context of quasar evolution}

The steep integrated spectral indices measured for the three QSOFEED quasars ($\alpha_{1.4}^{6}\sim-0.5$ to $-1.6$) place them within the growing population of radio-quiet quasars exhibiting optically thin synchrotron emission. In particular, the spectral indices measured here are fully consistent with those reported by \citet{njeri26} for nearby type~2 quasars, suggesting that steep-spectrum radio emission is a common characteristic of radio-quiet AGN.

Similar results have recently been reported for larger quasar samples. Using archival LoTSS (144\,MHz), FIRST (1.4\,GHz), and VLASS (3\,GHz) observations of 573 red quasars and a control sample of 1278 blue quasars selected from the SDSS over $0.2<z<2.4$, \citet{sargent26} found that compact red quasars preferentially exhibit steep radio spectra ($\alpha\sim-1$), which they interpret as evidence for synchrotron emission associated with AGN-driven shocks during a dusty evolutionary phase. Likewise, \citet{fawcett25} analysed a sample of dusty optically selected quasars at $1<z<1.5$ and found that they preferentially exhibit steep radio spectra ($\alpha<-0.5$), whereas unobscured quasars are more likely to display peaked radio spectra. They interpreted this difference within an evolutionary framework in which dusty quasars are observed during an early blow-out phase, when AGN-driven feedback progressively disperses the surrounding gas and dust before the system evolves into an unobscured type~1 quasar. Together, these studies suggest that steep-spectrum radio emission may represent a characteristic signature of quasars undergoing a feedback-dominated blow-out phase.

Although our targets are nearby type~2 quasars, their steep radio spectra closely resemble those measured in dusty quasars at higher redshift. Together with the disturbed host-galaxy morphologies discussed in the previous section, our results are consistent with an evolutionary scenario in which obscured quasars represent a feedback-dominated phase of galaxy evolution.

%%%%%%%%%%%%%%%%%%%%%%%%%%%%%%%%%%%%%%%%%%%%%%%%%%%%%%%%%%%%%%
\section{Conclusions}\label{sec:sum}

We have presented new Karl G. Jansky Very Large Array (VLA) A-configuration observations at 1.4 and 6\,GHz of three nearby optically selected radio-quiet quasars from the QSOFEED sample. The combination of sensitive L-band observations and sub-arcsecond imaging at 6\,GHz provides a detailed view of the radio continuum over a broad range of spatial scales, allowing us to investigate both the compact and diffuse radio components in these systems.

Our observations reveal compact radio structures extending up to $\sim4$--12\,kpc at 6\,GHz together with diffuse, low-surface-brightness emission reaching $\sim25$--75\,kpc at 1.4\,GHz. All three quasars exhibit steep integrated radio spectral indices ($-0.5\lesssim\alpha^{6}_{1.4}\lesssim-1.6$), consistent with non-thermal synchrotron emission. The spatially resolved in-band (4--8\,GHz) spectral index maps yield mean values of $\alpha\sim-1.0$, $-0.8$, and $-1.4$ for J0052, J0841, and J1152, respectively, broadly consistent with the integrated spectral indices and further supporting a non-thermal origin for the radio emission. Furthermore, all three objects lie above the far-infrared--radio correlation for star-forming galaxies, indicating that star formation alone cannot account for the observed radio luminosities.

The combination of compact jet-like structures at 6\,GHz, extended biconical and plume-like radio emission at 1.4\,GHz, and steep radio spectra strongly supports an AGN origin for the radio continuum. Our results are consistent with the growing evidence that a significant fraction of optically selected radio-quiet quasars host AGN-related structures despite their modest radio luminosities. While the present radio data alone cannot univoquely distinguish between compact or frustrated jets and synchrotron emission generated by shocks associated with AGN-driven winds, they provide compelling evidence that the radio emission is intimately linked to the feedback processes operating in these systems.

The host-galaxy properties further support this interpretation. Together with previous studies of the QSOFEED sample, our results suggest that these quasars span different stages of the merger sequence, from apparently undisturbed systems to ongoing and post-merger galaxies. This, together with the presence of extended radio emission with steep radio spectra is consistent with an evolutionary scenario in which galaxy interactions trigger the AGN, and the detected radio emission on different spatial scales has likely been produced by different AGN episodes. The similarity between the radio spectral properties of our nearby quasars and those measured in dusty quasars at higher redshifts further suggests that these systems may represent local analogues of the obscured ``blow-out'' phase of quasar evolution.

This work represents the first pilot study of an ongoing VLA programme targeting the QSOFEED sample. New multi-frequency VLA observations of the complete flux-limit sample of QSO2s are currently being obtained and will be presented in forthcoming publications, enabling the first statistical characterization of the radio properties of nearby radio-quiet type~2 quasars observed with matched sensitivity and angular resolution.

Finally, disentangling the relative roles of compact jets, AGN-driven winds, and their interaction with the host-galaxy ISM requires a genuinely multi-wavelength approach. Integral-field spectroscopy obtained with optical facilities such as \textit{Gran Telescopio Canarias}/MEGARA (Multi-Espectrógrafo en GTC de Alta Resolución para Astronomía), VLT/MUSE (Multi Unit Spectroscopic Explorer), and Keck/KCWI (Keck Cosmic Web Imager) will provide spatially resolved diagnostics of the ionized gas and its kinematics and stellar populations \citep[e.g.,][]{bessiere22, speranza24}. These observations, combined with \textit{JWST} studies tracing the warm molecular and ionized gas and dust components \citep[e.g.,][]{cra25,cra26,bianchin26,donnan26} and ALMA observations of the cold molecular gas reservoir \citep{cra22,ane23,ane25}, will enable a comprehensive view of the multi-phase gas impacted by AGN feedback. Equally important will be detailed comparisons with state-of-the-art hydrodynamic simulations tailored to individual systems \citep[e.g.,][]{mukherjee18ic,ane23}, together with the recently developed predictions for resolved radio spectral-index distributions produced by jet- and wind-driven feedback \citep{meenakshi26}. Such comparisons will provide a powerful framework for distinguishing between the dominant driving mechanisms, identifying the physical conditions under which feedback is most efficient, and ultimately quantifying the impact of AGN feedback on the evolution of massive galaxies.

%%%%%%%%%%%%%%%%%%%%%%%%%%%%%%%%%%%%%%%%%%%%%%%%%%%%%%%%%%%%%%
\begin{acknowledgements}
We thank the anonymous referee for their constructive and timely  report. AA is funded by the European Union (Widening Participation, ExGal-Twin, GA 101158446). CRA and AA acknowledge support from the Agencia Estatal de Investigaci\'on of the Ministerio de Ciencia, Innovaci\'on y Universidades (MCIU/AEI) under grants ``Tracking active galactic nuclei feedback from parsec to kiloparsec scales'', with reference PID2022$-$141105NB$-$I00, and ``Local windows into the most extreme phases of black hole growth'', with reference PID2025$-$176305NB$-$I00, and the European Regional Development Fund (ERDF). This work is part of grant CEX2025-001609-S, awarded to the Instituto de Astrofísica de Canarias under the Severo Ochoa Centre of Excellence program and funded by MICIU/AEI/10.13039/501100011033. FP acknowledges financial support from the Bando Ricerca Fondamentale INAF and "Programma di Ricerca Fondamentale INAF 2023 and 2024". MM acknowledges support by the European Research Council under ERC-AdG grant PICOGAL-101019746, and support by the DFG Research Unit FOR-5195. SGB acknowledges support from the Spanish grant PID2022-138560NB-I00, funded by MCIN/AEI/10.13039/501100011033/FEDER, EU. The National Radio Astronomy Observatory and Green Bank Observatory are facilities of the U.S. National Science Foundation operated under cooperative agreement by Associated Universities, Inc. LOFAR is the Low Frequency Array designed and constructed by ASTRON. It has observing, data processing, and data storage facilities in several countries, which are owned by various parties (each with their own funding sources), and which are collectively operated by the ILT foundation under a joint scientific policy.  
\end{acknowledgements}

% Please note that we have included the references below in
% order to compile the document, but we ask you to:

\bibliographystyle{aa_url} % style aa.bst
\bibliography{REF.bib}

% %%%%%%%%%%%%%%%%%%%%%%%%%%%%%%%%%%%%%%%%%%%%%%%%%%%%%%%%%%%%%%
% Example below of non-structurated natbib references  
% To use the v8.3 macros with this form of composition of bibliography,
% the option "bibyear" should be added to the command line
% "\documentclass[bibyear]{aa}".
% %%%%%%%%%%%%%%%%%%%%%%%%%%%%%%%%%%%%%%%%%%%%%%%%%%%%%%%%%%%%%%

% \begin{thebibliography}{}

%   \bibitem[1966]{baker} Baker, N. 1966,
%       in Stellar Evolution,
%       ed.\ R. F. Stein,\& A. G. W. Cameron
%       (Plenum, New York) 333

%    \bibitem[1988]{balluch} Balluch, M. 1988,
%       A\&A, 200, 58

%    \bibitem[1980]{cox} Cox, J. P. 1980,
%       Theory of Stellar Pulsation
%       (Princeton University Press, Princeton) 165

%    \bibitem[1969]{cox69} Cox, A. N.,\& Stewart, J. N. 1969,
%       Academia Nauk, Scientific Information 15, 1

%    \bibitem[1980]{mizuno} Mizuno H. 1980,
%       Prog. Theor. Phys., 64, 544
   
%    \bibitem[1987]{tscharnuter} Tscharnuter W. M. 1987,
%       A\&A, 188, 55
  
%    \bibitem[1992]{terlevich} Terlevich, R. 1992, in ASP Conf. Ser. 31,
%       Relationships between Active Galactic Nuclei and Starburst Galaxies,
%       ed. A. V. Filippenko, 13

%    \bibitem[1980a]{yorke80a} Yorke, H. W. 1980a,
%       A\&A, 86, 286

%    \bibitem[1997]{zheng} Zheng, W., Davidsen, A. F., Tytler, D. \& Kriss, G. A.
%       1997, preprint
% \end{thebibliography}

\begin{appendix}

\section{Summary of the VLA observations and image properties.}\label{ap:VLA}

%\FloatBarrier

\begin{strip}
\begin{minipage}{\textwidth}
\makeatletter
\def\@captype{table}
\makeatother
\centering
%\begin{table*}%1.56[!t]
\caption{Summary of the VLA observations and image properties.}
\centering
\begin{tabular}{lccccccc}
\hline\hline
Source &
Band &
$t_{\rm int}$ &
Bandpass  &
Gain  &
Synthesized beam &
rms &
Weighting \\
&
&
(min) & calibrator
& calibrator
&
($'' \times ''$, PA) &
($\mu$Jy beam$^{-1}$) &
\\
\hline
J0052 & L & 13.0 & 3C147 & J0059+0006 & 1.72$\times$1.34, 5$^\circ$ & 22.9 & Natural \\
J0052 & C & 8.3 & 3C147 & J0115-0127 & 0.42$\times$0.29, -35$^\circ$ & 9.6 & Briggs ($R=0.5$) \\
J0841 & L & 11.8 & 3C286 & J0825+0309 & 1.67$\times$1.29, -6$^\circ$  & 23.3 & Natural \\
J0841 & C & 12.3 & 3C286 & J0825+0309 & 0.38$\times$0.29, 29$^\circ$ & 6.9 & Briggs ($R=0.5$) \\
J1152 & L & 14.0 & 3C286 & J1224+0330  & 1.96$\times$1.40, -38$^\circ$ & 30.2 & Natural \\
J1152 & C & 11.3 & 3C286 & J1220+1420  & 0.36$\times$0.30, -4$^\circ$ & 7.9 & Briggs ($R=0.5$) \\
\hline
\end{tabular}
\tablefoot{Columns list the observing band, on-source integration time ($t_{\rm int}$), bandpass and gain calibrators, synthesized beam size (major axis $\times$ minor axis and position angle), image root-mean-square (rms) noise level, and imaging weighting. Self-calibration was applied to the C-band data.}
\label{tab:radio-obs}
%\end{table*}
\end{minipage}
\end{strip}

In Table~\ref{tab:radio-obs} we list all the properties related to the imaging in L and C bands of the VLA observations, such as the on-source integration time, bandpass and gain calibrators used, weighting and respective achieved synthesized beam sizes and root mean square noise levels.

\section{Imaging procedure for the radio spectral index maps}\label{ap:alpha}

To derive spatially resolved spectral index maps between 1.4 and 6\,GHz, we produced additional VLA L- and C-band images with imaging parameters chosen to reduce the difference in angular resolution between the two frequency bands. The spectral index was calculated as
\[
\alpha^{\nu_2}_{\nu_1} =
\frac{\log\left(S_{\nu_2}/S_{\nu_1}\right)}
{\log\left(\nu_2/\nu_1\right)},
\]
where $\nu_2>\nu_1$ and $S_\nu$ is the flux density at frequency $\nu$.

\begin{table}[!htbp]
\caption{Imaging parameters and properties of the VLA maps used for the spectral index analysis.}
\centering
\begin{tabular}{lcccc}
\hline\hline
Source &
Band &
Synthesized beam &
rms &
Robust \\
&
&
($'' \times ''$, PA) &
($\mu$Jy beam$^{-1}$) &
\\
\hline
J0052 & L  & 1.33$\times$1.16, 7$^\circ$ & 21.5 & 0.5 \\
J0052 & C &  1.54$\times$1.22, -12$^\circ$ & 15.7 &  2.0 \\

J0841 & L & 1.32$\times$1.12, -10$^\circ$  & 23.4 & 0.5 \\
J0841 & C & 1.42$\times$1.28, 21$^\circ$ & 20.5 & 2.0 \\

J1152 & L & 1.56$\times$1.15, -45$^\circ$ & 24.6 & 0.5 \\
J1152 & C & 1.54$\times$1.22, -12$^\circ$ & 15.1 & 2.0 \\
\hline

\end{tabular}
\tablefoot{Columns list the observing band, synthesized beam size (major axis $\times$ minor axis and position angle), image root-mean-square (rms) noise level, and Briggs weighting robust factor used imaging Briggs weighting.}
\label{tab:obs-alpha}
\end{table}

For the L-band data (1.4\,GHz), we adopted Briggs weighting with a robust parameter of 0.5, while the C-band data (6\,GHz) were imaged using a robust parameter of 2 (approaching natural weighting) and an additional $uv$ taper of $1\arcsec$. The $uv$ taper downweights longer baselines, reducing the angular resolution and improving sensitivity to extended emission. Although $uv$ tapering does not impose a specific synthesized beam, the adopted value brings the C-band resolution closer to that of the L-band data before convolution to a common beam.

The resulting images were regridded to the same pixel size using the CASA task \texttt{imregrid} and then convolved to a common restoring beam using the CASA task \texttt{imsmooth}. A $3\sigma$ threshold was applied in both bands when constructing the spectral index maps presented in Fig.~\ref{fig:alpha}. The convolved beam sizes are indicated by grey ellipses in the bottom-left corners of the $\alpha_{1.4\mathrm{GHz}}^{6\mathrm{GHz}}$ maps.

The in-band spectral index maps across the C-band frequency range (4--8\,GHz) were produced directly during imaging with the CASA \texttt{tclean} task, using the multi-term multi-frequency synthesis (\texttt{mtmfs}) algorithm with \texttt{nterms=2}. This approach models the frequency dependence of the continuum emission through a first-order Taylor expansion around the reference frequency, generating the zeroth-order (\texttt{.tt0}) and first-order (\texttt{.tt1}) Taylor-term images as part of the imaging process. The spectral index was then derived from their ratio, $\alpha=\mathrm{TT1}/\mathrm{TT0}$, where \texttt{.tt0} represents the intensity at the reference frequency and \texttt{.tt1} describes its first-order frequency dependence. The resulting in-band spectral index maps are presented in Fig.~\ref{fig:inband-alpha}.

\end{appendix}

\end{document}